\documentclass[%
 reprint,
 amsmath,amssymb,
 aps,
]{revtex4-2}

\usepackage{graphicx}
\usepackage{dcolumn}
\usepackage{bm}
\usepackage{xcolor}
\usepackage{soul}  
\usepackage{amsmath}
\usepackage{hyperref}
\hypersetup{colorlinks=true, citecolor=blue}

\usepackage{verbatim}

\begin{document}
\preprint{APS/123-QED}

\title{Recovering phase-resolved scattering parameters from time domain pulse data utilizing complex time delay}

\author{Isabella L. Giovannelli}
 \email{igiovann@umd.edu}
\affiliation{%
Maryland Quantum Materials Center, Department of Physics\\
 University of Maryland, College Park, Maryland 20742, USA
}%

\author{Steven M. Anlage}

\affiliation{%
Maryland Quantum Materials Center, Department of Physics\\
 University of Maryland, College Park, Maryland 20742, USA
}%

\date{\today}

\begin{abstract}
In this work, we demonstrate use of the recently established relationship between complex time delay and chirped pulse propagation properties (Giovannelli \textit{et al.}, \textit{J.\ Phys.\ Photonics} \textbf{8}, 035006 (2026)), to recover the complex transmission coefficients of an arbitrary non-Hermitian scattering system in the frequency domain. This is achieved using only the information acquired through time-domain pulse measurements by carefully measuring the temporal and center frequency shift that a pulse experiences after it travels through a linear dispersive multi-channel system. This work provides deeper insight into the relationship between pulse behavior and the locations of the complex-frequency poles and zeros of the scattering matrix. Additionally, this work deepens our understanding of the information contained within the imaginary part of the complex time delay and how it can be used in tandem with the real part for robust phase-retrieval of scattering parameters.
\end{abstract}

\maketitle


\textbf{Introduction.} The scattering matrix \cite{Newton1982_ScatteringTheoryWaves} provides a comprehensive description of how input waves (or states) sent into an arbitrary scattering system are related to their output. The magnitudes of its components hold information about how much of the wave is transmitted (off-diagonal terms) or reflected (diagonal terms), and the frequency derivative of the phase gives the group delay of the transmitted (or reflected) wave. Modern applications, such as detecting objects in opaque scattering media \cite{LeBer2025_DetectionCharacterizationTargets} and guiding light through time dependent complex media \cite{Mididoddi2025_ThreadingLightDynamic}, rely on having access to phase information, yet in many settings only the intensity can be reliably measured\,\cite{Andreoli2015_DeterministicControlBroadband,Mounaix2016_SpatiotemporalCoherentControl,Walmsley2009_CharacterizationUltrashortElectromagnetic,Popoff2010_MeasuringTransmissionMatrix,delHougne2025_VirtualVNA31,delHougne2025_VirtualVNA20,delHougne2025_VirtualVNA30,Chapman2006_FemtosecondDiffractiveImaging}. Consequently, developing a method that allows for phase information to be extracted from intensity information has been a long-standing problem of interest to the physics and engineering communities\,\cite{Fienup1987_PhaseRetrievalImage,Harrison1993_PhaseProblemCrystallography,Miao1999_ExtendingMethodologyX,Corbett2006_PauliProblemState,Shechtman2015_PhaseRetrievalApplication,Isinger2017_PhotoionizationTimeFrequency,Blais2021_CircuitQuantumElectrodynamics,Sytcevich2021_CharacterizingUltrashortLaser,Miao2025_ComputationalMicroscopyCoherent}.


Multiple methods have been developed to recover missing phase information from intensity measurements of complex quantities. A few of these approaches involve: assuming a minimum-phase response and using the Kramers--Kronig relation\,\cite{Kramers1927_DiffusionLumierePar,Kronig1926_TheoryDispersionX,Toll1956_CausalityDispersionRelation,Grosse1991_AnalysisReflectanceData,Mecozzi2016_KramersKronigCoherent}, or more explicitly the Bode relation\,\cite{Bode1940_RelationsAttenuationPhase,Bechhoefer2011_KramersKronigBode}, which requires all scattering zeros to be in the lower-half of the complex frequency plane; adding external hardware such as multiport junctions with power detectors\,\cite{Engen1972_ApplicationArbitrarySix,Engen1977_SixPortReflectometer,Engen1977_ImprovedCircuitImplementing} or tunable load networks\,\cite{delHougne2025_VirtualVNA30,delHougne2025_VirtualVNA31}; using engineered input states\,\cite{Morote2026_BroadbandControlLight}; performing iterative retrieval which requires many intensity patterns\,\cite{Miao1999_ExtendingMethodologyX,Zuo2003_AtomicResolutionImaging,Marchesini2003_XRayImage,Bunk2007_DiffractiveImagingPeriodic,Dremeau2015_ReferenceLessMeasurement,delHougne2016_IntensityOnlyMeasurement,Metzler2017_CoherentInverseScattering,Sytcevich2021_CharacterizingUltrashortLaser,Huang2021_GeneralizingGerchbergSaxton,Miao2025_ComputationalMicroscopyCoherent}; or using a nonlinear interaction that generates a reference internally\,\cite{Paul2001_ObservationTrainAttosecond,Trebino1993_UsingPhaseRetrieval,Iaconis1998_SpectralPhaseInterferometry,Mairesse2005_FrequencyResolvedOptical,Miranda2012_SimultaneousCompressionCharacterization,Isinger2019_AccuracyPrecisionRABBIT}.

In this Letter, we demonstrate 
an alternative approach to recovering scattering phase information by using the recently established relationship between complex time delay (CTD) and chirped time-domain pulse propagation properties\,(see Eq.\,\ref{Eq: Df Dt}). CTD is the extension of the well-known Wigner-Smith time delay \cite{Wigner1955_LowerLimitEnergy,Smith1960_LifetimeMatrixCollision,Eisenbud1948_FormalPropertiesNuclear} for unitary systems, to non-unitary dispersive systems \cite{Chen2021_GeneralizationWignerTime}. Specifically, we use transmission complex time delay\,\cite{Asano2016_AnomalousTimeDelays,Chen2022_UseTransmissionReflection} defined as,
\begin{align}
    \tau_{xy}=\frac{-i}{2\pi}\frac{\partial}{\partial f} \text{ln}\left(\text{det}[T_{xy}] \right)=\text{Re}\left[\tau_{xy}\right] + i\,\text{Im}\left[\tau_{xy}\right]
    \label{Eq: TD}
\end{align}
where $T_{xy}$ are components of the transmission matrix, a sub-matrix of the full scattering matrix $S$, and hence subunitary ($T^{\dagger}T\leq I$). In other words, by definition, the transmission matrix does not fully describe the energy entering and exiting the system, and is limited to only describing the transmission properties of the system.  

The experiment presented in this work uses a two-port scattering system. For a two-port system the scattering matrix reduces to, 
$
    S = \left(
\begin{matrix}
R_{11} & T_{12} \\
T_{21} & R_{22}
\end{matrix}\right)
$ 
where $T_{xy}$ and $R_{xx}$ are the transmission and reflection coefficients respectively. 
When $\tau_{xy}$ is real, it is simply the group delay of the pulse, but when it is negative or complex its interpretation becomes more complicated. The real part becomes negative when the Fourier components of the pulse are distorted as the result of the pulse encountering an anomalously dispersive resonance, leading to shifts in the peak of the pulse, giving the illusion that a part comes out before it goes in \cite{Garrett1970_PropagationGaussianLight,Crisp1971_ConceptGroupVelocity,Chu1982_LinearPulsePropagation,Boyd2002_SlowFastLight,Gehring2006_ObservationBackwardPulse,Stenner2003_SpeedInformationFast}. The imaginary part is nonzero in similar dispersive conditions, but its physical meaning has only been recently established. Predicted in Ref.\,\cite{Asano2016_AnomalousTimeDelays}, and experimentally confirmed in Ref.\,\cite{Giovannelli2025_PhysicalInterpretationImaginary}, it has been found that the imaginary component of CTD is indicative of a center frequency shift in a pulse as it travels through a resonant system; it can predict what that shift is and how large it can be.  CTD is discussed in more detail in the Supp. Mat.\,\cite{SuppMat}, section III.

\begin{figure}[ht!]
    \includegraphics[width=0.45\textwidth]{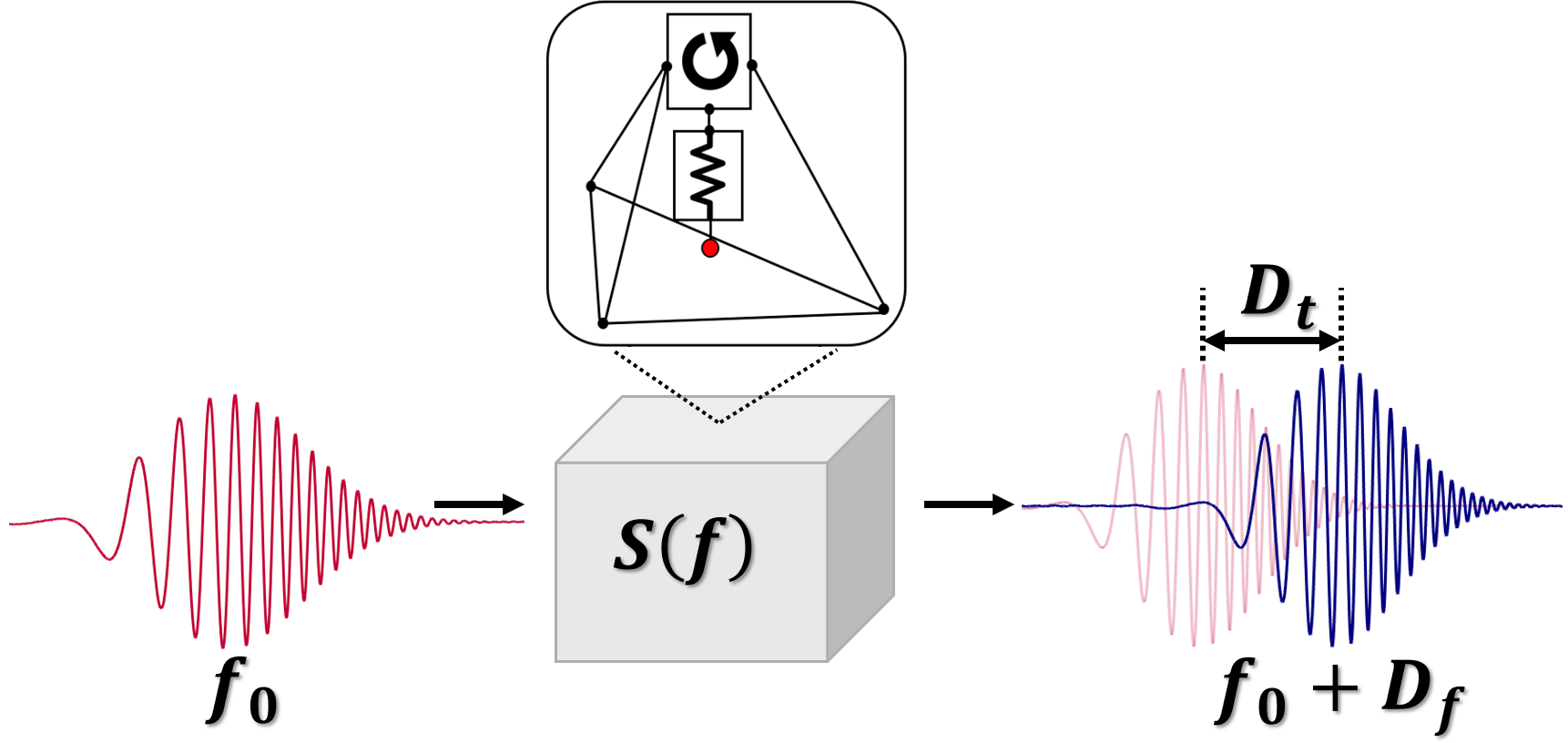}
    \caption{A chirped Gaussian pulse with center frequency $f_0$ is sent through a scattering system $S(f)$ and experiences a time shift ($D_t$) and center frequency shift ($D_f$). The upper inset is a schematic of the scattering system used to illustrate the results. It is a tetrahedral microwave graph where a circulator, attenuator, and short are attached at the apex in order to break scattering reciprocity ($T_{21}\neq T_{12}$).}
    \label{ExperimentSetup}
\end{figure}

In previous work \cite{Giovannelli2026_ChirpedPulseAnalysis}, a relationship between CTD and chirped pulse characteristics has been established:
\begin{align}
    D_f=-\tilde{\Delta}^2\text{Im}[\tau_{xy}] \quad\quad D_t=\text{Re}[\tau_{xy}]-\Omega'\delta_t^2\text{Im}[\tau_{xy}]
    \label{Eq: Df Dt}
\end{align}
where $D_f$ and $D_t$ are the shifts in center frequency and time the chirped pulse experiences (see Fig.\ \ref{ExperimentSetup}), $\Omega'$ is the chirp rate, $\delta_t=\frac{\delta_T}{2\sqrt{2\text{ln2}}}$ where $\delta_T$ is the FWHM of the pulse in the time domain, and $\tilde{\Delta}=\frac{1}{2\pi}\sqrt{\Omega'^2\delta_t^2+\delta_t^{-2}} =\frac{\delta_f}{2\sqrt{2 \text{ln}2}}$ where $\delta_f$ is the frequency bandwidth of the pulse. Equation\,(\ref{Eq: Df Dt}) is valid only where $\delta_f$ is smaller than the 3-dB bandwidth of an excited resonance in the scattering system. 

While Eq.\,\ref{Eq: Df Dt} provides us a physical connection between CTD and pulse characteristics, it also provides a link between scattering properties in the frequency domain and pulse behavior. Here we demonstrate that by measuring the temporal and spectral shifts of a chirped Gaussian pulse, together with a single phase anchor, we are able to reconstruct the entire corresponding scattering parameter in magnitude and phase where the chirp provides independent control of the temporal and spectral widths of the pulse and hence the sensitivity of each channel. This degree of freedom that the chirp provides is why such pulses are used in a wide range of applications, from qubit control\,\cite{Kuzmanovic2024_HighFidelityRobust} to gravitational-wave astronomy\,\cite{LIGOScientificCollaboration2025_GW250114TestingHawkings}.

Previously in Ref.\,\cite{Giovannelli2026_ChirpedPulseAnalysis}, we confirmed the validity of Eq.\,(\ref{Eq: Df Dt}) and used it in the forward direction, where CTD is used to predict chirped pulse time-domain behavior in a resonant scattering system. Here we work in the other direction: we show that by using a single chirped pulse at each of many center frequencies 
we are able to obtain complex $\tau_{xy}(f)$, and subsequently integrate to obtain $T_{xy}(f)$ in both magnitude and phase. 
The remaining integration constants are found by using one of the chirped pulses as an anchor. Its phase is measured against a phase-coherent reference and is the only phase-coherent measurement the method requires. This result is demonstrated using a wave-chaotic dispersive two-port non-reciprocal ($T_{21}\neq T_{12}$) tetrahedral microwave graph resonator with overlapping modes (see Fig.\ \ref{ExperimentSetup}). Since the system is non-reciprocal, $T_{21}$ and $T_{12}$ are obtained independently with no assumed relation between them. We verify our results with complex $T_{xy}$ measured in the frequency domain using a network analyzer. 

Our result establishes that the temporal and spectral intensity centroids of a transmitted chirped pulse, together with a single phase anchor, form a complete set of local observables to determine the complex scattering response. This is achieved without a minimum-phase assumption, external hardware, nonlinear interactions or iterative retrieval. Since chirped Gaussian pulse detection is routine for optical and acoustic waves, the same two centroids ($D_t$ and $D_f$) are available wherever a wavepacket's arrival time and center frequency can be measured. 

\textbf{Theory.} In this work we present results for the transmission case ($T_{xy}$) but since Eq.\,\ref{Eq: Df Dt} is also applicable to reflected pulses\,\cite{Giovannelli2026_ChirpedPulseAnalysis} these results should be applicable to the reflection case as well. The magnitude and phase of the scattering parameters are obtained by inverting Eqs.\,\ref{Eq: TD} and \ref{Eq: Df Dt} as described below. Let $T_{xy}=|T_{xy}|e^{i\phi_{xy}}$,
\begin{align}
    |T_{xy}(f)|&=M_0\,\text{exp}\left[\frac{-2\pi}{\tilde{\Delta}^2}\int_{f_0}^{f} D_f(f') \,\,df'\right] \label{Eq: T_mag}\\
    \phi_{xy}(f) &=P_0+2\pi\int_{f_0}^{f}\left(D_t(f')-\frac{\Omega'\delta_t^2D_f(f')}{\tilde{\Delta}^2}\right)\, df'
\label{Eq: phi}
\end{align}
where the integration constant is resolved by using a single pulse at frequency $f_0$ as an anchor. The integration constants for the magnitude and phase are written below as $M_0$ and $P_0$ respectively.
\begin{align}
    M_0 = \left|\frac{\tilde{V}_o(f_0)}{\tilde{V}_i(f_0)}\right| \quad\quad P_0=\text{arg}\left[\frac{\tilde{V}_o(f_0)}{\tilde{V}_i(f_0)}\right]
\label{Eq: integration const}
\end{align}
where $\tilde{V}_o$ and $\tilde{V}_i$ are the Fourier transforms of the chosen output pulse and incident reference pulse respectively.

The integrands of Eqs.\,\ref{Eq: T_mag} and \ref{Eq: phi} are equal to the real and imaginary parts of complex time delay (Eq.\,\ref{Eq: TD}), respectively. We see that information about $|T|$ is entirely determined by $\text{Im}[\tau_{xy}]$ or equivalently the center frequency shifts of a chirped Gaussian pulse ($D_f$). The phase is then entirely dependent on $\text{Re}[\tau_{xy}]$, which for chirped pulses is equal to a (tunable) combination of their temporal and spectral shifts.

It has been shown \,\,\cite{Chen2021_GeneralizationWignerTime,Chen2021_StatisticsComplexWigner,Chen2022_UseTransmissionReflection} that CTD is a rich source of information and can be used to find the locations of the zeros and poles of the scattering matrix. Specifically, since $\text{Re}[\tau_{xy}]$ directly tracks the phase it allows for scattering zeros on either side of the real axis of the complex frequency plane to be differentiated from each other. This is made apparent in the analytical decomposition of $\tau_T$ into its poles and zeros given in Ref.\,\cite{Chen2022_UseTransmissionReflection}, and  Eqs.\,5-8 in the Supp. Mat.\,\cite{SuppMat}. Magnitude-only methods such as Kramers--Kronig/Bode phase retrieval\,\cite{Kramers1927_DiffusionLumierePar,Kronig1926_TheoryDispersionX,Bode1940_RelationsAttenuationPhase} cannot distinguish zeros from their complex conjugates. They return the minimum-phase solution and fail whenever zeros lie in the upper half of the complex frequency plane\,\cite{Bechhoefer2011_KramersKronigBode}. The method presented here avoids this issue entirely and resolves the ambiguity directly.

\begin{figure}[ht!]
    \includegraphics[width=0.48\textwidth]{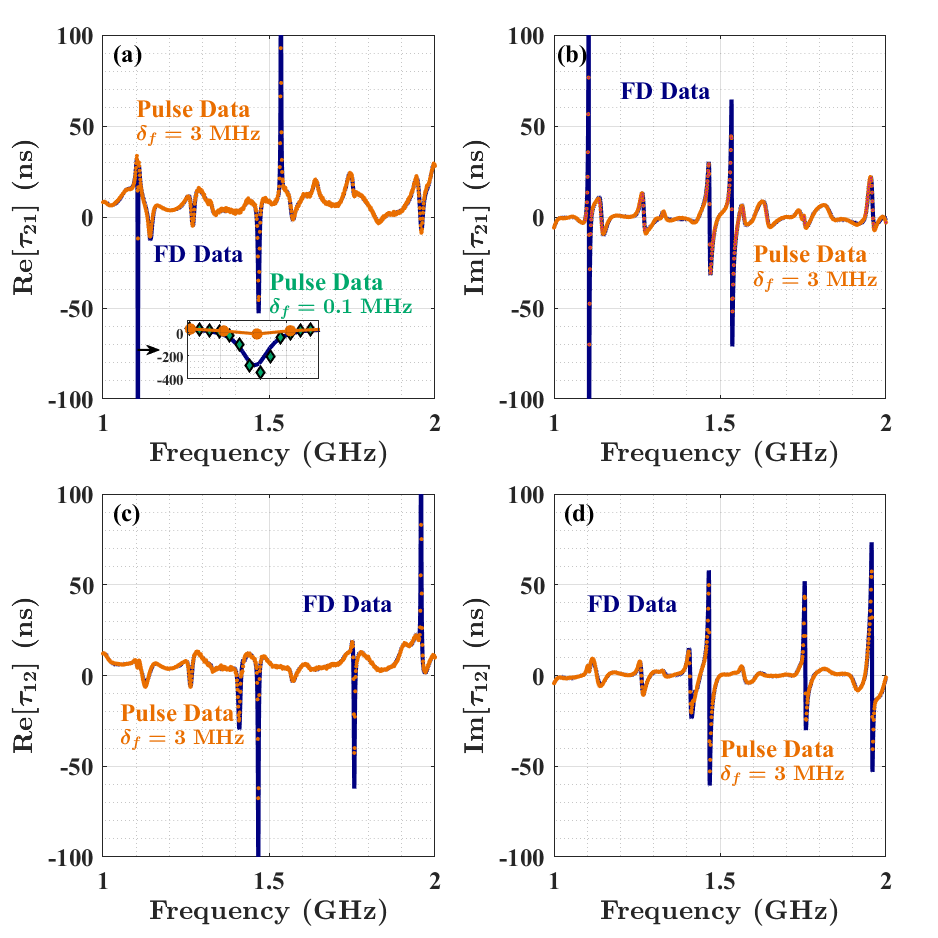}
    \caption{Real and imaginary components of complex transmission time delay as a function of frequency for transmission through a microwave graph. The top (bottom) row a, b (c,d) corresponds to the case where the pulse is traveling from port 1(2) to port 2(1).  The real and imaginary parts are plotted separately in respective columns. The blue curves correspond to data that was measured using a network analyzer, referred to as frequency domain (FD) data. The orange dots correspond to data taken using the time domain (TD) pulse setup depicted in Fig.\,\ref{ExperimentSetup} for the case where the pulse has a 3 MHz frequency bandwidth. The inset in (a) additionally shows the case where we instead use a pulse with a 0.1 MHz frequency bandwidth, plotted as green diamonds.} 
    \label{TimeDelay}
\end{figure}
\textbf{Experiment.} We verified this phase-retrieval method using a wave-chaotic non-reciprocal ($T_{12}\neq T_{21}$) tetrahedral microwave graph as our scattering system $S(f)$, depicted in Fig.\,\ref{ExperimentSetup}, which consists of 6 coaxial cables (with rationally independent bond lengths\,\cite{Kottos1997_QuantumChaosGraphs,Kottos2003_QuantumGraphsSimple}), a circulator, attenuator, and short. In contrast with the single-loop ring graph\,\cite{Waltner2013_ScatteringRingGraph,Chen2022_UseTransmissionReflection}, tetrahedral graphs are complex resonant structures with chaotic statistical properties  \,\cite{Kottos1997_QuantumChaosGraphs,Kottos1999_PeriodicOrbitTheory,Hul2004_ExperimentalSimulationQuantum,Li2017_RandomMatrixTheory,Chen2020_PerfectAbsorptionComplex,Chen2021_StatisticsComplexWigner,Hofmann2021_SpectralDualityGraphs,Lu2023_ImplicationsSpectralInterlacing,Ghutishvili2023_ImpedanceStatisticsCable,Dietz2024_ClosedOpenSuperconducting,Shaibe2025_SuperuniversalStatisticsComplex}. A more detailed schematic of the measurement and design of the resonator are presented in Fig.\,1 of the Supp. Mat.\,\cite{SuppMat}. 

To perform the pulse experiment depicted in Fig.\,\ref{ExperimentSetup} we used a Tektronix model AWG70001B arbitrary waveform generator (AWG) to generate a chirped Gaussian pulse with a temporal width $\delta_T$ of 219\,ns, chirp rate $\Omega\,'$ of 0.03\,GHz\,rad/$\mu$s, and a frequency bandwidth $\delta_f$ of 3\,MHz. The pulse is sent through the tetrahedral graph and the transmitted pulse is measured on the oscilloscope (Keysight/Infiniium model UXR0104A). To verify our results, we performed a separate measurement using a network analyzer (Keysight model M9804A) to directly measure the complex scattering parameters of the tetrahedral microwave graph. The network analyzer was calibrated at the ports of the graph using a Keysight ECal Module (N4691D).  


\begin{figure*}[ht!]
    \centering
    \includegraphics[width=\textwidth]{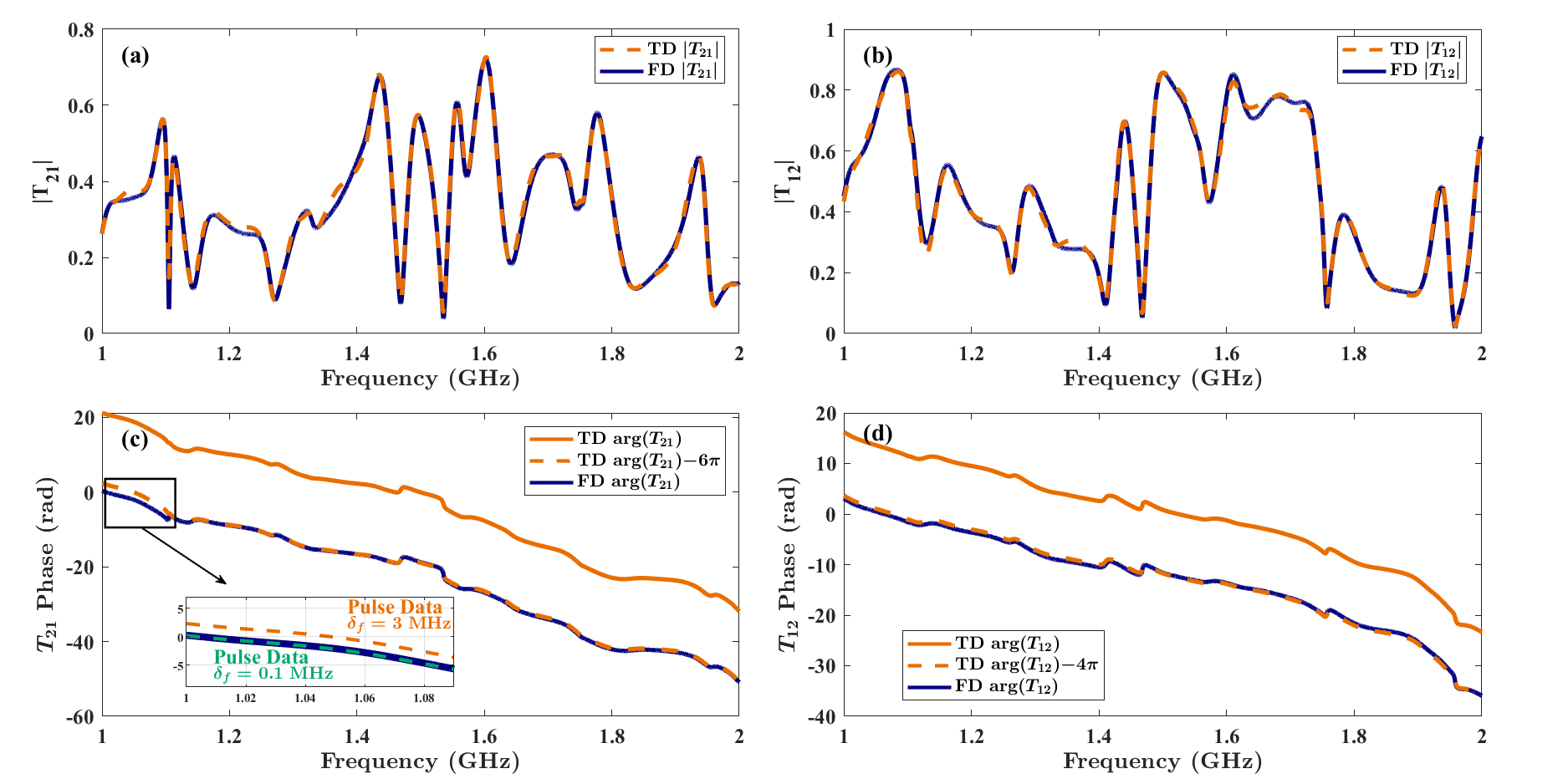}
    \caption{The magnitude (top row, a, b) and phase (bottom row, c, d) of complex transmission scattering parameters $S_{21}$ and $S_{12}$ as a function of frequency for scattering from a tetrahedral microwave graph. The first column corresponds to the case where the pulse is traveling from port 1 to 2 and the second to the 2 to 1 case. The blue curves correspond to FD data measured using a network analyzer. The orange data is obtained using the time domain pulse setup shown in Fig.\,\ref{ExperimentSetup} for the case where the pulse has a 3\,MHz frequency bandwidth. The inset in (c) shows an additional case for a pulse with 0.1\,MHz bandwidth, plotted in green.}
    \label{SParam}
\end{figure*}

\textbf{Results.} In Fig.\,\ref{TimeDelay} we demonstrate how the CTD is recovered using the measured temporal $D_t$ and spectral $D_f$ shifts in the transmitted pulses. The top row of the figure corresponds to the case where the pulse is traveling from port 1 to port 2 and the bottom row is for the reverse direction. The first column corresponds to the real parts and the second column is the imaginary parts of the CTD. The orange dots are the CTD found from the pulse experiment utilizing $\delta_f=3$ MHz chirped pulses. These are verified by the dark blue curves which are the CTD found in an independent experiment using frequency domain (FD) data from the network analyzer. The chirped pulses with 1000 separate center frequencies were used over the 1-2\,GHz band. It is clear that this is fine enough resolution to resolve the majority of the CTD variation except at particularly sharp resonances. The inset in Fig.\,\ref{TimeDelay}(a) demonstrates how we are able to resolve these finer features utilizing a pulse with a smaller frequency bandwidth $\delta_f$ of 0.1\,MHz. This highlights one of the main constraints in our approach where we require the frequency bandwidth of the pulse to be smaller than the bandwidth of the excited resonances.

Integrating the results in Fig.\,\ref{TimeDelay} over frequency by using Eqs.\,\ref{Eq: T_mag}-\ref{Eq: integration const} we are able to obtain the magnitude and phase of the transmission coefficient, shown in Fig.\,\ref{SParam}, for both propagation directions of the non-reciprocal scattering system. The top row corresponds to the magnitude of the respective scattering parameters and the bottom row is the reconstructed phase. The first column is for the case where the pulse is traveling from port 1 to port 2, and the second column is the opposite. Data acquired using the TD pulse experiment is plotted in orange and is again compared against FD data acquired using a network analyzer (dark blue). Here we see that we are able to recover both the magnitude and phase of the complex transmission scattering parameters within $\pm 0.015$ and $\pm 0.7$ rad respectively. The integer multiples of $2\pi$ subtracted in Figs.\,\ref{SParam}(c)-(d) are done only to allow for easy comparison. 

\textbf{Discussion.} The pulse frequency shift ($D_f$) and time shift ($D_t)$ are obtained from the data using only intensity centroids. Specifically, $ D_f = f_c^{out}-f_c^{in}$ and $ D_t = t_c^{out}-t_c^{in}$ where $f_c$ and $t_c$ (the respective pulse's center frequency and transmission time) are found by calculating the first moment of the transmitted pulse power spectral density\,$|\tilde{V}(f)|^2$, and temporal envelope\,$|V(t)|^2$,
\begin{align}
   f_c = \frac{\int |\tilde{V}(f)|^2f\:df}{\int |\tilde{V}(f)|^2\:df}
\label{Eq: f_c}
\end{align}
\begin{align}
   t_c = \frac{\int |V(t)|^2t\:dt}{\int |V(t)|^2\:dt}
\label{Eq: t_c}
\end{align}
Thus, $D_f$ (or $D_t$) can be found with phase-blind methods. For example, $D_f$ can be determined from power spectra measured using a Fabry–Pérot scanning interferometer \,\cite{Marzenell2000_LimitationsGuidelinesMeasuring}, spectrometer, or optical spectrum analyzer\,\cite{Hui2022_FiberOpticMeasurementTechniques}. Similarly, $D_t$ can be found using a photodetector\,\cite{Asano2016_AnomalousTimeDelays} or streak camera\,\cite{Elias2024_TenfoldSensitivityIncrease}. The only phase information necessary to resolve the full scattering parameter using the method presented here is that from a single coherent reference pulse with center frequency $f_0$. This information from one pulse can be used across the full frequency band as long as the pulse used is sufficiently narrow in bandwidth. If this information cannot be obtained, then the calculated transmission phase will be offset by a frequency-independent constant as shown in Fig.\,2(a) in the Supp. Mat.\,\cite{SuppMat}. In the experiment presented here, the full time-domain waveform is measured on the oscilloscope, and we determine the intensity spectrum through a Fourier transform. If the intensity spectrum can be measured directly then this is not necessary since only intensity information is needed to find $D_f$ (or $D_t$).

The inset in Fig.\,\ref{SParam}(c) demonstrates how the deviation in the phase deduced from time domain pulse experiment can be resolved by using a pulse with a finer resolution, in this case with pulses of $\delta_f =0.1$\,MHz bandwidth. Comparing with the $\delta_f =3$ MHz pulse bandwidth  case over the same frequency range (1-1.096\,GHz), the error (rms) shrinks from $\pm 2.03$\,rad to $\pm 0.10$\,rad. The phase is found by integrating Re[$\tau_{xy}$], which accumulates visible error when the pulse bandwidth is too large. Additionally, the results are anchored using a single pulse data set. In this case, the reference pulse had a center frequency of 1.4995\,GHz, right in the center of the band we measured over, for both transmission directions. If we chose an anchor that was closer to the sharp resonant mode (around 1.04\,GHz) we are able to roughly close the gap but this then shifts the rest of the data, resulting in incorrect phase values for the rest of the band. Thus, to get the best results over a wide frequency range, it is best to use pulses whose bandwidth is small enough to resolve all the resonances. See the Supp. Mat.\,\cite{SuppMat}\,section II for more details.  

Another advantage of this approach is that there is great flexibility to modify the parameters of the time-domain pulses that are used to extract the CTD and hence the complex transmission coefficient.  Equation (\ref{Eq: Df Dt}) shows that both the chirp rate $\Omega\,'$ and pulse duration $\delta_t$ can be varied to alter the relative contributions of the real and imaginary parts of CTD to the measured pulse frequency and time shifts.  This allows for redundant information on the CTD to be extracted at a given pulse center frequency, improving the determination of this key complex quantity.  In addition, choosing variable pulse durations enables variable frequency resolution of the scattering system behavior, which is important for resolving fine features in the dispersive transmission properties, as demonstrated in Figs.\,\ref{TimeDelay}(a) and \ref{SParam}(c).

\textbf{Conclusions} In this work we showed that the full complex transmission scattering parameter as a function of frequency can be acquired using primarily intensity information ($D_t$ and $D_f$) from chirped-pulse scattering, combined with a single coherent reference pulse taken at one frequency in the band. This is achieved using the recently established relationship (Eq.\,\ref{Eq: Df Dt}) between pulse time and frequency shifts $D_t$, $D_f$ and complex time delay \cite{Giovannelli2026_ChirpedPulseAnalysis}. These two shifts fix the real and imaginary parts of complex time delay at a given pulse center frequency. Varying the center frequency and integrating then allows for the complex transmission coefficient $T_{xy}$ to be obtained using a single reference pulse as the only phase-sensitive input. Thus, instead of performing phase-retrieval using constraints or iteration, this process acquires the frequency derivatives of the phase and of $\ln|T_{xy}|$ directly from measured time-domain pulse delay and spectral shifts. Here we applied this principle to a wave-chaotic non-reciprocal tetrahedral microwave graph, recovering both $T_{21}$ and $T_{12}$ separately, and verified the results using an independent frequency domain measurement with a network analyzer that measures the transmission scattering parameter directly. This was achieved without a minimum-phase assumption, added hardware, or iterative retrieval. Our approach requires only that the pulse frequency bandwidth is smaller than the 3 dB-linewidth of the excited resonances and for the arrival time and pulse center frequency intensity centroids be measurable along with a single coherent anchor pulse. Lastly, since complex time delay can be written in terms of the  poles and zeros of the scattering matrix\,\cite{Chen2021_GeneralizationWignerTime,Chen2022_UseTransmissionReflection}, this same measurement offers a way to locate them in the complex frequency plane in an experiment where phase information may be difficult to obtain.


\begin{acknowledgments}
 We thank Thomas Antonsen for helpful discussions.  This work was supported by NSF/RINGS under grant No. ECCS-2148318, ONR under grant N000142312507, and DARPA WARDEN under grant HR00112120021.
\end{acknowledgments}

\newpage
\bibliography{Main}

@article{SuppMat,
    title = {See Supplemental Material at [URL will be inserted by publisher]},
    author = {Giovannelli, Isabella L and Anlage, Steven M},
    year = {2026},
    journal = {the Supplemental Material contains additional information on the details of the experiment, the nuances with choosing the right reference pulse, and a more detailed introduction to complex time delay},
}

@misc{Erb2026_UnifiedApproachControlling,
  title = {Unified Approach to Controlling Scattering in Non-{{Hermitian}} Systems},
  author = {Erb, Jared and Shaibe, Nadav and Anlage, Steven M.},
  year = 2026,
  eprint = {2609.13085},
  archivePrefix = {arXiv},
  primaryClass = {physics.optics},
  doi = {10.48550/arXiv.2609.13085},
  langid = {english}
}

@article{Giovannelli2026_ChirpedPulseAnalysis,
  title = {Chirped Pulse Analysis and Control in Non-{{Hermitian}} Scattering Systems Using Complex Time Delay},
  author = {Giovannelli, Isabella L and Anlage, Steven M and Antonsen, Thomas M},
  year = {2026},
  journal = {Journal of Physics: Photonics},
  volume = {8},
  number = {3},
  pages = {035006},
  issn = {2515-7647},
  doi = {10.1088/2515-7647/ae7b9b}
}

@misc{Morote2026_BroadbandControlLight,
  title = {Broadband {{Control}} of {{Light}} through {{Complex Media}} via {{Automatic Self-Referencing Transmission Matrix Characterisation}}},
  author = {Morote, Marcos Maestre and Mounaix, Mickael and Komonen, Andrew and Plöschner, Martin and Carpenter, Joel},
  year = {2026},
  month = jul,
  eprint = {2607.29047},
  archivePrefix = {arXiv},
  primaryClass = {physics.optics},
  doi = {10.48550/arXiv.2607.29047}
}

@article{Giovannelli2025_PhysicalInterpretationImaginary,
  title = {Physical {{Interpretation}} of {{Imaginary Time Delay}}},
  author = {Giovannelli, Isabella L. and Anlage, Steven M.},
  year = {2025},
  journal = {Physical Review Letters},
  volume = {135},
  number = {4},
  pages = {043801},
  publisher = {American Physical Society},
  doi = {10.1103/nnk7-xy4v}
}

@article{delHougne2025_VirtualVNA20,
  author  = {del Hougne, Philipp},
  title   = {Virtual {VNA} 2.0: Ambiguity-Free Scattering Matrix Estimation by Terminating Not-Directly-Accessible Ports with Tunable and Coupled Loads},
  journal = {IEEE Trans. Antennas Propag.},
  year    = {2025},
  volume  = {73},
  issue = {7},
  pages = {4903-4908},
  doi    = {10.1109/TAP.2025.3553371}
}

@article{delHougne2025_VirtualVNA30,
  author  = {del Hougne, Philipp},
  title   = {Virtual {VNA} 3.0: Unambiguous Scattering Matrix Estimation for
             Non-Reciprocal Systems by Leveraging Tunable and Coupled Loads},
  journal = {IEEE Trans. Instrum. Meas.},
  year    = {2025},
  volume = {74},
  pages = {1-15},
  doi = {10.1109/TIM.2025.3598388}
}

@article{delHougne2025_VirtualVNA31,
  author  = {del Hougne, Philipp},
  title   = {Virtual {VNA} 3.1: Non-Coherent-Detection-Based Non-Reciprocal
             Scattering Matrix Estimation Leveraging a Tunable Load Network},
  journal = {IEEE Trans. Instrum. Meas.},
  year    = {2025},
  volume = {75},
  pages = {1-12},
  doi = {10.1109/TIM.2025.3637955}
}

@article{LeBer2025_DetectionCharacterizationTargets,
  title = {Detection and Characterization of Targets in Complex Media Using Fingerprint Matrices},
  author = {Le Ber, Arthur and Goïcoechea, Antton and Rachbauer, Lukas M. and Lambert, William and Jia, Xiaoping and Fink, Mathias and Tourin, Arnaud and Rotter, Stefan and Aubry, Alexandre},
  year = {2025},
  journal = {Nature Physics},
  volume = {21},
  number = {10},
  pages = {1609--1615},
  publisher = {Nature Publishing Group},
  issn = {1745-2481},
  doi = {10.1038/s41567-025-03016-2}
}

@article{LIGOScientificCollaboration2025_GW250114TestingHawkings,
  title = {{{GW250114}}: {{Testing Hawking}}'s {{Area Law}} and the {{Kerr Nature}} of {{Black Holes}}},
  shorttitle = {{{GW250114}}},
  author = {{LIGO Scientific Collaboration} and {Virgo Collaboration} and {KAGRA Collaboration}},
  year = {2025},
  journal = {Physical Review Letters},
  volume = {135},
  number = {11},
  pages = {111403},
  publisher = {American Physical Society},
  doi = {10.1103/kw5g-d732}
}

@article{Miao2025_ComputationalMicroscopyCoherent,
  title = {Computational Microscopy with Coherent Diffractive Imaging and Ptychography},
  author = {Miao, Jianwei},
  year = 2025,
  journal = {Nature},
  volume = {637},
  number = {8045},
  pages = {281--295},
  publisher = {Nature Publishing Group},
  issn = {1476-4687},
  doi = {10.1038/s41586-024-08278-z},
  copyright = {2025 Springer Nature Limited},
  langid = {english}
}

@article{Mididoddi2025_ThreadingLightDynamic,
  title = {Threading Light through Dynamic Complex Media},
  author = {Mididoddi, Chaitanya K. and Kilpatrick, Robert J. and Sharp, Christina and del Hougne, Phillip and Horsley, Simon A. R. and Phillips, David B.},
  year = {2025},
  journal = {Nature Photonics},
  volume = {19},
  number = {4},
  pages = {434--440},
  publisher = {Nature Publishing Group},
  issn = {1749-4893},
  doi = {10.1038/s41566-025-01642-z}
}

@article{Shaibe2025_SuperuniversalStatisticsComplex,
   author = {Shaibe, Nadav and Erb, Jared M. and Anlage, Steven M.},
   title = {Superuniversal Statistics of Complex Time Delays in Non-{H}ermitian Scattering Systems},
   journal = {Physical Review Letters},
   volume = {134},
   number = {14},
   pages = {147203},
   DOI = {10.1103/PhysRevLett.134.147203},
   url = {https://link.aps.org/doi/10.1103/PhysRevLett.134.147203},
   year = {2025},
   type = {Journal Article}
}

@article{Shaibe2025_SuperuniversalStatisticsTopological,
  title = {Superuniversal Statistics with Topological Origins for Non-{{Hermitian}} Scattering Singularities},
  author = {Shaibe, Nadav and Erb, Jared M. and Anlage, Steven M.},
  year = 2025,
  journal = {Physical Review Research},
  volume = {7},
  number = {4},
  pages = {043185},
  publisher = {American Physical Society},
  issn = {2643-1564},
  doi = {10.1103/l46w-xv5k},
  langid = {english}
}

@misc{Angulo2024_ExperimentalEvidenceThat,
      title={Experimental evidence that a photon can spend a negative amount of time in an atom cloud}, 
      author={Daniela Angulo and Kyle Thompson and Vida-Michelle Nixon and Andy Jiao and Howard M. Wiseman and Aephraim M. Steinberg},
      year={2024},
      eprint={2409.03680},
      archivePrefix={arXiv},
      primaryClass={quant-ph},
      url={https://arxiv.org/abs/2409.03680}, 
}

@article{Dietz2024_ClosedOpenSuperconducting,
  author  = {Dietz, B. and Klaus, T. and Masi, M. and Miski-Oglu, M. and Richter, A. and Skipa, T. and Wunderle, M.},
  title   = {Closed and open superconducting microwave waveguide networks as a model for quantum graphs},
  journal = {Phys. Rev. E}, volume = {109}, pages = {034201}, year = {2024},
  doi     = {10.1103/PhysRevE.109.034201}}

@article{Elias2024_TenfoldSensitivityIncrease,
  title = {Tenfold Sensitivity Increase in Streak Camera Detection by Propagation Synchronous Integration without Compromising Time Resolution},
  author = {Elias, Eduard and Sasbrink, Bart and Summ, Patrick and Croce, Roberta and {van Mourik}, Frank},
  year = 2024,
  journal = {Review of Scientific Instruments},
  volume = {95},
  number = {2},
  pages = {023101},
  issn = {0034-6748},
  doi = {10.1063/5.0185730}
}

@article{Kuzmanovic2024_HighFidelityRobust,
  title = {High-Fidelity Robust Qubit Control by Phase-Modulated Pulses},
  author = {Kuzmanović, Marko and Björkman, Isak and McCord, John J. and Dogra, Shruti and Paraoanu, Gheorghe Sorin},
  year = {2024},
  journal = {Physical Review Research},
  volume = {6},
  number = {1},
  pages = {013188},
  publisher = {American Physical Society},
  doi = {10.1103/PhysRevResearch.6.013188}
}

@article{Ma2024_ExperimentalRealizationAnti,
  title = {Experimental Realization of Anti-Unitary Wave-Chaotic Photonic Topological Insulator Graphs Showing {{Kramers}} Degeneracy and Symplectic Ensemble Statistics},
  author = {Ma, Shukai and Anlage, Steven M.},
  year = 2024,
  journal = {Advanced Optical Materials},
  volume = {12},
  number = {7},
  pages = {2301852},
  issn = {2195-1071},
  doi = {10.1002/adom.202301852},
  langid = {english}
}

@article{Ghutishvili2023_ImpedanceStatisticsCable,
  title = {Impedance Statistics of Cable Networks That Model Quantum Graphs},
  author = {Ghutishvili, Tornike and Chen, Lei and Anlage, Steven M. and Antonsen, Thomas M.},
  year = {2023},
  journal = {Physical Review Research},
  volume = {5},
  number = {3},
  pages = {033195},
  publisher = {American Physical Society},
  doi = {10.1103/PhysRevResearch.5.033195}
}

@article{Lu2023_ImplicationsSpectralInterlacing,
  title = {Implications of {{Spectral Interlacing}} for {{Quantum Graphs}}},
  author = {Lu, Junjie and Hofmann, Tobias and Kuhl, Ulrich and Stöckmann, Hans-Jürgen},
  year = {2023},
  journal = {Entropy},
  volume = {25},
  number = {1},
  pages = {109},
  publisher = {Multidisciplinary Digital Publishing Institute},
  issn = {1099-4300},
  doi = {10.3390/e25010109}
}

@article{Chen2022_UseTransmissionReflection,
  title = {Use of Transmission and Reflection Complex Time Delays to Reveal Scattering Matrix Poles and Zeros: {{Example}} of the Ring Graph},
  shorttitle = {Use of Transmission and Reflection Complex Time Delays to Reveal Scattering Matrix Poles and Zeros},
  author = {Chen, Lei and Anlage, Steven M.},
  year = {2022},
  journal = {Physical Review E},
  shortjournal = {Phys. Rev. E},
  volume = {105},
  number = {5},
  pages = {054210},
  publisher = {American Physical Society},
  doi = {10.1103/PhysRevE.105.054210}
}

@book{Hui2022_FiberOpticMeasurementTechniques,
  title = {Fiber-{{Optic Measurement Techniques}}},
  author = {Hui, Rongqing and O'Sullivan, Maurice},
  year = 2022,
  edition = {2},
  publisher = {Elsevier},
  isbn = {978-0-323-90957-0},
  langid = {english}
}

@article{Blais2021_CircuitQuantumElectrodynamics,
  title = {Circuit Quantum Electrodynamics},
  author = {Blais, Alexandre and Grimsmo, Arne L. and Girvin, S. M. and Wallraff, Andreas},
  year = {2021},
  journal = {Reviews of Modern Physics},
  volume = {93},
  number = {2},
  pages = {025005},
  issn = {0034-6861, 1539-0756},
  doi = {10.1103/RevModPhys.93.025005}
}

@article{Chen2021_GeneralizationWignerTime,
  title = {Generalization of {W}igner time delay to subunitary scattering systems},
  author = {Chen, Lei and Anlage, Steven M. and Fyodorov, Yan V.},
  journal = {Phys. Rev. E},
  volume = {103},
  issue = {5},
  pages = {L050203},
  numpages = {7},
  year = {2021},
  month = {May},
  publisher = {American Physical Society},
  doi = {10.1103/PhysRevE.103.L050203},
  url = {https://link.aps.org/doi/10.1103/PhysRevE.103.L050203}
}

@article{Chen2021_StatisticsComplexWigner,
  author  = {Chen, L. and Anlage, S. M. and Fyodorov, Y. V.},
  title   = {Statistics of Complex {W}igner Time Delays as a Counter of {S}-Matrix Poles: Theory and Experiment},
  journal = {Phys. Rev. Lett.}, volume = {127}, pages = {204101}, year = {2021},
  doi     = {10.1103/PhysRevLett.127.204101}}

@article{Hofmann2021_SpectralDualityGraphs,
  title = {Spectral Duality in Graphs and Microwave Networks},
  author = {Hofmann, Tobias and Lu, Junjie and Kuhl, Ulrich and Stöckmann, Hans-Jürgen},
  year = {2021},
  journal = {Physical Review E},
  volume = {104},
  number = {4},
  pages = {045211},
  publisher = {American Physical Society},
  doi = {10.1103/PhysRevE.104.045211}
}

@article{Huang2021_GeneralizingGerchbergSaxton,
  title = {Generalizing the {{Gerchberg}}–{{Saxton}} Algorithm for Retrieving Complex Optical Transmission Matrices},
  author = {Huang, Guoqiang and Wu, Daixuan and Luo, Jiawei and Lu, Liang and Li, Fan and Shen, Yuecheng and Li, Zhaohui},
  year = {2021},
  journal = {Photonics Research},
  volume = {9},
  number = {1},
  pages = {34--42},
  publisher = {Optica Publishing Group},
  issn = {2327-9125},
  doi = {10.1364/PRJ.406010}
}

@article{Sytcevich2021_CharacterizingUltrashortLaser,
  title = {Characterizing Ultrashort Laser Pulses with Second Harmonic Dispersion Scans},
  author = {Sytcevich, Ivan and Guo, Chen and Mikaelsson, Sara and Vogelsang, Jan and Viotti, Anne-Lise and Alonso, Benjam{\'i}n and Romero, Rosa and Guerreiro, Paulo T. and Sola, {\'I}{\~n}igo J. and L'Huillier, Anne and Crespo, Helder and Miranda, Miguel and Arnold, Cord L.},
  year = 2021,
  journal = {Journal of the Optical Society of America B},
  volume = {38},
  number = {5},
  pages = {1546},
  issn = {0740-3224, 1520-8540},
  doi = {10.1364/JOSAB.412535},
  langid = {english}
}

@article{Chen2020_PerfectAbsorptionComplex,
author={Chen, Lei
and Kottos, Tsampikos
and Anlage, Steven M.},
title={Perfect absorption in complex scattering systems with or without hidden symmetries},
journal={Nature Communications},
year={2020},
month={Nov},
day={17},
volume={11},
number={1},
pages={5826},
issn={2041-1723},
doi={10.1038/s41467-020-19645-5},
url={https://doi.org/10.1038/s41467-020-19645-5}
}

@article{Isinger2019_AccuracyPrecisionRABBIT,
  author  = {Isinger, M. and Busto, D. and Mikaelsson, S. and Zhong, S. and
             Guo, C. and Sali\'eres, P. and Arnold, C. L. and L'Huillier, A. and Gisselbrecht, M.},
  title   = {Accuracy and Precision of the {RABBIT} Technique},
  journal = {Philos. Trans. R. Soc. A},
  volume  = {377},
  number  = {2145},
  pages   = {20170475},
  year    = {2019},
  doi     = {10.1098/rsta.2017.0475}
}

@article{Isinger2017_PhotoionizationTimeFrequency,
  title = {Photoionization in the Time and Frequency Domain},
  author = {Isinger, M. and Squibb, R. J. and Busto, D. and Zhong, S. and Harth, A. and Kroon, D. and Nandi, S. and Arnold, C. L. and Miranda, M. and Dahlstr{\"o}m, J. M. and Lindroth, E. and Feifel, R. and Gisselbrecht, M. and L'Huillier, A.},
  year = 2017,
  journal = {Science},
  volume = {358},
  number = {6365},
  pages = {893--896},
  publisher = {American Association for the Advancement of Science},
  doi = {10.1126/science.aao7043}
}

@article{Li2017_RandomMatrixTheory,
  title = {Random Matrix Theory Approach to Chaotic Coherent Perfect Absorbers},
  author = {Li, Huanan and Suwunnarat, Suwun and Fleischmann, Ragnar and Schanz, Holger and Kottos, Tsampikos},
  journal = {Phys. Rev. Lett.},
  volume = {118},
  issue = {4},
  pages = {044101},
  numpages = {6},
  year = {2017},
  month = {Jan},
  publisher = {American Physical Society},
  doi = {10.1103/PhysRevLett.118.044101},
  url = {https://link.aps.org/doi/10.1103/PhysRevLett.118.044101}
}

@inproceedings{Metzler2017_CoherentInverseScattering,
  author    = {Metzler, Christopher A. and Sharma, Manoj K. and
               Nagesh, Sudarshan and Baraniuk, Richard G. and
               Cossairt, Oliver and Veeraraghavan, Ashok},
  title     = {Coherent Inverse Scattering via Transmission Matrices:
               Efficient Phase Retrieval Algorithms and a Public Dataset},
  booktitle = {IEEE International Conference on Computational Photography (ICCP)},
  pages     = {1--16},
  year      = {2017},
  doi       = {10.1109/ICCPHOT.2017.7951483}
}

@article{Asano2016_AnomalousTimeDelays,
  title = {Anomalous Time Delays and Quantum Weak Measurements in Optical Micro-Resonators},
  author = {Asano, M. and Bliokh, K. Y. and Bliokh, Y. P. and Kofman, A. G. and Ikuta, R. and Yamamoto, T. and Kivshar, Y. S. and Yang, L. and Imoto, N. and {\"O}zdemir, {\c S} K. and Nori, F.},
  year = {2016},
  journal = {Nature Communications},
  volume = {7},
  number = {1},
  pages = {13488},
  publisher = {Nature Publishing Group},
  issn = {2041-1723},
  doi = {10.1038/ncomms13488}
}

@article{delHougne2016_IntensityOnlyMeasurement,
  author  = {del Hougne, Philipp and Rajaei, Boshra and Daudet, Laurent and
             Lerosey, Geoffroy},
  title   = {Intensity-Only Measurement of Partially Uncontrollable
             Transmission Matrix: Demonstration with Wave-Field Shaping in a
             Microwave Cavity},
  journal = {Opt. Express},
  volume  = {24},
  number  = {16},
  pages   = {18631--18641},
  year    = {2016},
  doi     = {10.1364/OE.24.018631}
}

@article{Mecozzi2016_KramersKronigCoherent,
  title = {Kramers–{{Kronig}} Coherent Receiver},
  author = {Mecozzi, Antonio and Antonelli, Cristian and Shtaif, Mark},
  year = {2016},
  journal = {Optica},
  volume = {3},
  number = {11},
  pages = {1220--1227},
  publisher = {Optica Publishing Group},
  issn = {2334-2536},
  doi = {10.1364/OPTICA.3.001220}
 
}

@article{Mounaix2016_SpatiotemporalCoherentControl,
  title = {Spatiotemporal {{Coherent Control}} of {{Light}} through a {{Multiple Scattering Medium}} with the {{Multispectral Transmission Matrix}}},
  author = {Mounaix, Mickael and Andreoli, Daria and Defienne, Hugo and Volpe, Giorgio and Katz, Ori and Gr{\'e}sillon, Samuel and Gigan, Sylvain},
  year = 2016,
  journal = {Physical Review Letters},
  volume = {116},
  number = {25},
  pages = {253901},
  publisher = {American Physical Society},
  doi = {10.1103/PhysRevLett.116.253901}
}

@article{Andreoli2015_DeterministicControlBroadband,
  title = {Deterministic Control of Broadband Light through a Multiply Scattering Medium via the Multispectral Transmission Matrix},
  author = {Andreoli, Daria and Volpe, Giorgio and Popoff, S{\'e}bastien and Katz, Ori and Gr{\'e}sillon, Samuel and Gigan, Sylvain},
  year = 2015,
  journal = {Scientific Reports},
  volume = {5},
  number = {1},
  pages = {10347},
  publisher = {Nature Publishing Group},
  issn = {2045-2322},
  doi = {10.1038/srep10347},
  copyright = {2015 The Author(s)},
  langid = {english}
}

@article{Dremeau2015_ReferenceLessMeasurement,
  author  = {Dr\'{e}meau, Angelique and Liutkus, Antoine and Martina, David and Katz, Ori and Sch\"ulke, Christophe and Krzakala, Florent and Gigan, Sylvain and Daudet, Laurent},
  title   = {Reference-Less Measurement of the Transmission Matrix of a Highly Scattering Material Using a {DMD} and Phase Retrieval Techniques},
  journal = {Opt. Express},
  volume  = {23},
  number  = {9},
  pages   = {11898--11911},
  year    = {2015},
  doi     = {10.1364/OE.23.011898}
}

@article{Shechtman2015_PhaseRetrievalApplication,
  author  = {Shechtman, Yoav and Eldar, Yonina C. and Cohen, Oren and
             Chapman, Henry N. and Miao, Jianwei and Segev, Mordechai},
  title   = {Phase Retrieval with Application to Optical Imaging:
             A Contemporary Overview},
  journal = {IEEE Signal Process. Mag.},
  volume  = {32}, number = {3}, pages = {87--109}, year = {2015},
  doi     = {10.1109/MSP.2014.2352673}
}

@article{Bliokh2013_GoosHanchenImbert,
  title = {Goos–Hänchen and Imbert–Fedorov Beam Shifts: An Overview},
  author = {Bliokh, K Y and Aiello, A},
  year = {2013},
  journal = {Journal of Optics},
  volume = {15},
  number = {1},
  pages = {014001},
  issn = {2040-8978, 2040-8986},
  doi = {10.1088/2040-8978/15/1/014001},
}

@article{Waltner2013_ScatteringRingGraph,
   author = {Waltner, D. and Smilansky, U.},
   title = {Scattering from a ring graph - A Simple Model for the Study of Resonances},
   journal = {Acta Physica Polonica A},
   volume = {124},
   number = {6},
   pages = {1087-1090},
   year = {2013},
   url = {http://dx.doi.org/10.12693/APhysPolA.124.1087},
   type = {Journal Article}
}

@article{Miranda2012_SimultaneousCompressionCharacterization,
  author  = {Miranda, Miguel and Fordell, Thomas and Arnold, Cord and
             L'Huillier, Anne and Crespo, Helder},
  title   = {Simultaneous Compression and Characterization of Ultrashort Laser Pulses Using Chirped Mirrors and Glass Wedges},
  journal = {Opt. Express},
  volume  = {20},
  number  = {1},
  pages   = {688--697},
  year    = {2012},
  doi     = {10.1364/OE.20.000688}
}

@article{Bechhoefer2011_KramersKronigBode,
  title = {Kramers--{{Kronig}}, {{Bode}}, and the Meaning of Zero},
  author = {Bechhoefer, John},
  year = 2011,
  journal = {American Journal of Physics},
  volume = {79},
  number = {10},
  pages = {1053--1059},
  issn = {0002-9505, 1943-2909},
  doi = {10.1119/1.3614039},
  langid = {english}
}

@article{Bortolozzo2010_SlowFastLight,
   author = {Bortolozzo, U. and Residori, S. and Huignard, J. P Pierre},
   title = {Slow and fast light: basic concepts and recent advancements based on nonlinear wave‐mixing processes},
   journal = {Laser \& Photonics Reviews},
   volume = {4},
   number = {4},
   pages = {483–498},
   ISSN = {1863-8880
1863-8899},
   DOI = {10.1002/lpor.200910022},
   year = {2010},
   type = {Journal Article}
}

@article{Brunner2010_MeasuringSmallLongitudinal,
  title = {Measuring {{Small Longitudinal Phase Shifts}}: {{Weak Measurements}} or {{Standard Interferometry}}?},
  shorttitle = {Measuring {{Small Longitudinal Phase Shifts}}},
  author = {Brunner, Nicolas and Simon, Christoph},
  year = {2010},
  journal = {Physical Review Letters},
  volume = {105},
  number = {1},
  pages = {010405},
  publisher = {American Physical Society},
  doi = {10.1103/PhysRevLett.105.010405}
}

@article{Popoff2010_MeasuringTransmissionMatrix,
  title = {Measuring the {{Transmission Matrix}} in {{Optics}}: {{An Approach}} to the {{Study}} and {{Control}} of {{Light Propagation}} in {{Disordered Media}}},
  shorttitle = {Measuring the {{Transmission Matrix}} in {{Optics}}},
  author = {Popoff, S. M. and Lerosey, G. and Carminati, R. and Fink, M. and Boccara, A. C. and Gigan, S.},
  year = {2010},
  journal = {Physical Review Letters},
  volume = {104},
  number = {10},
  pages = {100601},
  issn = {0031-9007, 1079-7114},
  doi = {10.1103/PhysRevLett.104.100601}
}

@article{Merano2009_ObservingAngularDeviations,
  title = {Observing Angular Deviations in the Specular Reflection of a Light Beam},
  author = {Merano, M. and Aiello, A. and Van Exter, M. P. and Woerdman, J. P.},
  year = {2009},
  journal = {Nature Photonics},
  volume = {3},
  number = {6},
  pages = {337--340},
  issn = {1749-4885, 1749-4893},
  doi = {10.1038/nphoton.2009.75},
  url = {https://www.nature.com/articles/nphoton.2009.75},
  urldate = {2025-05-02},
  langid = {english},
}

@article{Walmsley2009_CharacterizationUltrashortElectromagnetic,
  author  = {Walmsley, Ian A. and Dorrer, Christophe},
  title   = {Characterization of ultrashort electromagnetic pulses},
  journal = {Adv. Opt. Photonics},
  volume  = {1}, number = {2}, pages = {308--437}, year = {2009},
  doi     = {10.1364/AOP.1.000308}
}

@article{Bunk2007_DiffractiveImagingPeriodic,
  title = {Diffractive Imaging for Periodic Samples: Retrieving One-Dimensional Concentration Profiles across Microfluidic Channels},
  author = {Bunk, Oliver and Diaz, Ana and Pfeiffer, Franz and David, Christian and Schmitt, Bernd and Satapathy, Dillip K. and Van Der Veen, J. Friso},
  year = {2007},
  journal = {Acta Crystallographica Section A Foundations of Crystallography},
  volume = {63},
  number = {4},
  pages = {306--314},
  issn = {0108-7673},
  doi = {10.1107/S0108767307021903}
}

@article{Chapman2006_FemtosecondDiffractiveImaging,
  author  = {Chapman, Henry N. and Barty, Anton and Bogan, Michael J. and others},
  title   = {Femtosecond diffractive imaging with a soft-X-ray free-electron laser},
  journal = {Nat. Phys.},
  volume  = {2}, number = {12}, pages = {839--843}, year = {2006},
  doi     = {10.1038/nphys461}
}

@article{Corbett2006_PauliProblemState,
  title = {The Pauli Problem, State Reconstruction and Quantum-Real Numbers},
  author = {Corbett, J.V.},
  year = {2006},
  journal = {Reports on Mathematical Physics},
  volume = {57},
  number = {1},
  pages = {53--68},
  issn = {00344877},
  doi = {10.1016/S0034-4877(06)80008-X}
}

@article{Gehring2006_ObservationBackwardPulse,
  title = {Observation of {{Backward Pulse Propagation Through}} a {{Medium}} with a {{Negative Group Velocity}}},
  author = {Gehring, George M. and Schweinsberg, Aaron and Barsi, Christopher and Kostinski, Natalie and Boyd, Robert W.},
  year = {2006},
  journal = {Science},
  volume = {312},
  number = {5775},
  pages = {895--897},
  issn = {0036-8075, 1095-9203},
  doi = {10.1126/science.1124524},
  url = {https://www.science.org/doi/10.1126/science.1124524},
  urldate = {2025-04-24},
  langid = {english},
}

@article{Mairesse2005_FrequencyResolvedOptical,
  author  = {Mairesse, Y. and Qu\'{e}r\'{e}, F.},
  title   = {Frequency-Resolved Optical Gating for Complete Reconstruction of
             Attosecond Bursts},
  journal = {Phys. Rev. A},
  volume  = {71},
  number  = {1},
  pages   = {011401},
  year    = {2005},
  doi     = {10.1103/PhysRevA.71.011401}
}

@article{Brunner2004_DirectMeasurementSuperluminal,
  title = {Direct {{Measurement}} of {{Superluminal Group Velocity}} and {{Signal Velocity}} in an {{Optical Fiber}}},
  author = {Brunner, Nicolas and Scarani, Valerio and Wegm{\"u}ller, Mark and Legr{\'e}, Matthieu and Gisin, Nicolas},
  year = {2004},
  journal = {Physical Review Letters},
  volume = {93},
  number = {20},
  pages = {203902},
  publisher = {American Physical Society},
  doi = {10.1103/PhysRevLett.93.203902}
}

@article{Hul2004_ExperimentalSimulationQuantum,
  author  = {Hul, O. and Bauch, S. and Pako{\'n}ski, P. and Savytskyy, N. and {\.Z}yczkowski, K. and Sirko, L.},
  title   = {Experimental simulation of quantum graphs by microwave networks},
  journal = {Phys. Rev. E}, volume = {69}, pages = {056205}, year = {2004},
  doi     = {10.1103/PhysRevE.69.056205}}

@article{Solli2004_FastLightSlow,
   author = {Solli, D. R. and McCormick, C. F. and Chiao, R. Y. and Popescu, S. and Hickmann, J. M.},
   title = {Fast Light, Slow Light, and Phase Singularities: A Connection to Generalized Weak Values},
   journal = {Physical Review Letters},
   volume = {92},
   number = {4},
   pages = {043601},
   DOI = {10.1103/PhysRevLett.92.043601},
   url = {https://link.aps.org/doi/10.1103/PhysRevLett.92.043601
https://journals.aps.org/prl/pdf/10.1103/PhysRevLett.92.043601},
   year = {2004},
   type = {Journal Article}
}

@article{Aharonov2003_SuperluminalTunnellingTimes,
  title = {Superluminal Tunnelling Times as Weak Values},
  author = {Aharonov, Yakir and Erez, Noam and Reznik, Benni},
  year = {2003},
  journal = {Journal of Modern Optics},
  volume = {50},
  number = {6-7},
  pages = {1139--1149},
  publisher = {Taylor \& Francis},
  issn = {0950-0340},
  doi = {10.1080/09500340308234558}
}

@article{Kottos2003_QuantumGraphsSimple,
doi = {10.1088/0305-4470/36/12/337},
url = {https://dx.doi.org/10.1088/0305-4470/36/12/337},
year = {2003},
month = {mar},
publisher = {},
volume = {36},
number = {12},
pages = {3501},
author = {Tsampikos Kottos and  Uzy Smilansky},
title = {Quantum graphs: a simple model for chaotic scattering},
journal = {Journal of Physics A: Mathematical and General}
}

@article{Marchesini2003_XRayImage,
  title = {X-Ray Image Reconstruction from a Diffraction Pattern Alone},
  author = {Marchesini, S. and He, H. and Chapman, H. N. and Hau-Riege, S. P. and Noy, A. and Howells, M. R. and Weierstall, U. and Spence, J. C. H.},
  year = {2003},
  journal = {Physical Review B},
  volume = {68},
  number = {14},
  pages = {140101},
  publisher = {American Physical Society},
  doi = {10.1103/PhysRevB.68.140101}
}

@article{Stenner2003_SpeedInformationFast,
  title = {The Speed of Information in a ‘Fast-Light’ Optical Medium},
  author = {Stenner, Michael D. and Gauthier, Daniel J. and Neifeld, Mark A.},
  year = {2003},
  journal = {Nature},
  volume = {425},
  number = {6959},
  pages = {695--698},
  issn = {0028-0836, 1476-4687},
  doi = {10.1038/nature02016},
  url = {https://www.nature.com/articles/nature02016},
  urldate = {2025-04-24},
  langid = {english},
}

@article{Zuo2003_AtomicResolutionImaging,
  title = {Atomic {{Resolution Imaging}} of a {{Carbon Nanotube}} from {{Diffraction Intensities}}},
  author = {Zuo, J. M. and Vartanyants, I. and Gao, M. and Zhang, R. and Nagahara, L. A.},
  year = {2003},
  journal = {Science},
  volume = {300},
  number = {5624},
  pages = {1419--1421},
  issn = {0036-8075, 1095-9203},
  doi = {10.1126/science.1083887}
}

@incollection{Boyd2002_SlowFastLight,
    author = {Boyd, Robert W. and Gauthier, Daniel J.},
    title = "{Slow and fast light}",
    booktitle = "{Progress in Optics, E. Wolf Ed.}",
    publisher = {Elsevier Science},
    year = {2002}, 
}

@article{Paul2001_ObservationTrainAttosecond,
  author  = {Paul, P. M. and Toma, E. S. and Breger, P. and Mullot, G. and
             Aug\'{e}, F. and Balcou, Ph. and Muller, H. G. and Agostini, P.},
  title   = {Observation of a Train of Attosecond Pulses from High Harmonic
             Generation},
  journal = {Science},
  volume  = {292},
  number  = {5522},
  pages   = {1689--1692},
  year    = {2001},
  doi     = {10.1126/science.1059413}
}

@article{Marzenell2000_LimitationsGuidelinesMeasuring,
  title = {Limitations and Guidelines for Measuring the Spectral Width of Ultrashort Light Pulses with a Scanning {{Fabry}}--{{P\'erot}} Interferometer},
  author = {Marzenell, S. and Beigang, R. and Wallenstein, R.},
  year = {2000},
  journal = {Applied Physics B},
  volume = {71},
  number = {2},
  pages = {185--191},
  issn = {0946-2171, 1432-0649},
  doi = {10.1007/s003400000370},
  copyright = {http://www.springer.com/tdm},
  langid = {english}
}

@article{Wang2000_GainAssistedSuperluminal,
   author = {Wang, L. J. and Kuzmich, A. and Dogariu, A.},
   title = {Gain-assisted superluminal light propagation},
   journal = {Nature},
   volume = {406},
   number = {6793},
   pages = {277–279},
   ISSN = {1476-4687},
   DOI = {10.1038/35018520},
   url = {https://doi.org/10.1038/35018520
https://www.nature.com/articles/35018520.pdf},
   year = {2000},
   type = {Journal Article}
}

@article{Kottos1999_PeriodicOrbitTheory,
  author  = {Kottos, T. and Smilansky, U.},
  title   = {Periodic Orbit Theory and Spectral Statistics for Quantum Graphs},
  journal = {Ann. Phys.}, volume = {274}, pages = {76--124}, year = {1999},
  doi     = {10.1006/aphy.1999.5904}}

@article{Miao1999_ExtendingMethodologyX,
  title = {Extending the Methodology of {{X-ray}} Crystallography to Allow Imaging of Micrometre-Sized Non-Crystalline Specimens},
  author = {Miao, Jianwei and Charalambous, Pambos and Kirz, Janos and Sayre, David},
  year = {1999},
  journal = {Nature},
  volume = {400},
  number = {6742},
  pages = {342--344},
  publisher = {Nature Publishing Group},
  issn = {1476-4687},
  doi = {10.1038/22498}
}

@article{Iaconis1998_SpectralPhaseInterferometry,
  author  = {Iaconis, Chris and Walmsley, Ian A.},
  title   = {Spectral Phase Interferometry for Direct Electric-Field
             Reconstruction of Ultrashort Optical Pulses},
  journal = {Opt. Lett.},
  volume  = {23},
  number  = {10},
  pages   = {792--794},
  year    = {1998},
  doi     = {10.1364/OL.23.000792}
}

@article{Balcou1997_DualOpticalTunneling,
  title = {Dual {{Optical Tunneling Times}} in {{Frustrated Total Internal Reflection}}},
  author = {Balcou, {\relax Ph}. and Dutriaux, L.},
  year = {1997},
  month = feb,
  journal = {Physical Review Letters},
  volume = {78},
  number = {5},
  pages = {851--854},
  publisher = {American Physical Society},
  doi = {10.1103/PhysRevLett.78.851}
}

@article{Kottos1997_QuantumChaosGraphs,
  author  = {Kottos, T. and Smilansky, U.},
  title   = {Quantum Chaos on Graphs},
  journal = {Phys. Rev. Lett.}, volume = {79}, pages = {4794--4797}, year = {1997},
  doi     = {10.1103/PhysRevLett.79.4794}}

@article{Steinberg1995_HowMuchTime,
  title = {How {{Much Time Does}} a {{Tunneling Particle Spend}} in the {{Barrier Region}}?},
  author = {Steinberg, Aephraim M.},
  year = {1995},
  journal = {Physical Review Letters},
  volume = {74},
  number = {13},
  pages = {2405--2409},
  publisher = {American Physical Society},
  doi = {10.1103/PhysRevLett.74.2405}
}

@article{Harrison1993_PhaseProblemCrystallography,
  title = {Phase Problem in Crystallography},
  author = {Harrison, Robert W.},
  year = {1993},
  journal = {Journal of the Optical Society of America A},
  volume = {10},
  number = {5},
  pages = {1046},
  issn = {1084-7529, 1520-8532},
  doi = {10.1364/JOSAA.10.001046}
}

@article{Trebino1993_UsingPhaseRetrieval,
  author  = {Trebino, Rick and Kane, Daniel J.},
  title   = {Using Phase Retrieval to Measure the Intensity and Phase of
             Ultrashort Pulses: Frequency-Resolved Optical Gating},
  journal = {J. Opt. Soc. Am. A},
  volume  = {10},
  number  = {5},
  pages   = {1101--1111},
  year    = {1993},
  doi     = {10.1364/JOSAA.10.001101}
}

@article{Grosse1991_AnalysisReflectanceData,
  title = {Analysis of Reflectance Data Using the {{Kramers-Kronig Relations}}},
  author = {Grosse, P. and Offermann, V.},
  year = 1991,
  journal = {Applied Physics A},
  volume = {52},
  number = {2},
  pages = {138--144},
  issn = {1432-0630},
  doi = {10.1007/BF00323731},
  langid = {english}
}

@article{Aharonov1988_HowResultMeasurement,
   author = {Aharonov, Yakir and Albert, David Z. and Vaidman, Lev},
   title = {How the result of a measurement of a component of the spin of a spin-1/2 particle can turn out to be 100},
   journal = {Physical Review Letters},
   volume = {60},
   number = {14},
   pages = {1351-1354},
   DOI = {10.1103/PhysRevLett.60.1351},
   url = {https://link.aps.org/doi/10.1103/PhysRevLett.60.1351
https://journals.aps.org/prl/pdf/10.1103/PhysRevLett.60.1351},
   year = {1988},
   type = {Journal Article}
}

@incollection{Fienup1987_PhaseRetrievalImage,
  author    = {Fienup, J. R. and Dainty, J. C.},
  title     = {Phase Retrieval and Image Reconstruction for Astronomy},
  booktitle = {Image Recovery: Theory and Application},
  editor    = {Stark, H.},
  publisher = {Academic Press},
  address   = {Orlando},
  year      = {1987},
  chapter   = {7}
}

@article{Chan1985_AngularShiftGaussian,
  title = {Angular Shift of a Gaussian Beam Reflected near the Brewster Angle},
  author = {Chan, C. Chiu and Tamir, T.},
  year = {1985},
  journal = {Optics Letters},
  volume = {10},
  number = {8},
  pages = {378},
  issn = {0146-9592, 1539-4794},
  doi = {10.1364/OL.10.000378},
  url = {https://opg.optica.org/abstract.cfm?URI=ol-10-8-378},
  urldate = {2025-05-02},
  langid = {english},
}

@article{Chu1982_LinearPulsePropagation,
  title = {Linear {{Pulse Propagation}} in an {{Absorbing Medium}}},
  author = {Chu, S. and Wong, S.},
  year = {1982},
  journal = {Physical Review Letters},
  shortjournal = {Phys. Rev. Lett.},
  volume = {48},
  number = {11},
  pages = {738--741},
  publisher = {American Physical Society},
  doi = {10.1103/PhysRevLett.48.738}
}

@book{Newton1982_ScatteringTheoryWaves,
  author    = {Newton, Roger G.},
  title     = {Scattering Theory of Waves and Particles},
  edition   = {2},
  publisher = {Springer-Verlag},
  address   = {New York},
  year      = {1982}
}

@article{Engen1977_ImprovedCircuitImplementing,
  author  = {Engen, Glenn F.},
  title   = {An Improved Circuit for Implementing the Six-Port Technique of
             Microwave Measurements},
  journal = {IEEE Trans. Microwave Theory Tech.},
  volume  = {25},
  number  = {12},
  pages   = {1080--1083},
  year    = {1977},
  doi={10.1109/TMTT.1977.1129278}
}

@article{Engen1977_SixPortReflectometer,
  author  = {Engen, Glenn F.},
  title   = {The Six-Port Reflectometer: An Alternative Network Analyzer},
  journal = {IEEE Trans. Microwave Theory Tech.},
  volume  = {25},
  number  = {12},
  pages   = {1075--1080},
  year    = {1977},
  doi     = {10.1109/TMTT.1977.1129277}
}

@article{Kogelnik1974_RaysStoredEnergy,
  title = {Rays, Stored Energy, and Power Flow in Dielectric Waveguides},
  author = {Kogelnik, H. and Weber, H. P.},
  year = {1974},
  month = {feb},
  journal = {JOSA},
  volume = {64},
  number = {2},
  pages = {174--185},
  publisher = {Optica Publishing Group},
  doi = {10.1364/JOSA.64.000174}
}

@article{Engen1972_ApplicationArbitrarySix,
  author  = {Engen, Glenn F. and Hoer, Cletus A.},
  title   = {Application of an Arbitrary Six-Port Junction to
             Power-Measurement Problems},
  journal = {IEEE Trans. Instrum. Meas.},
  volume  = {21},
  number  = {4},
  pages   = {470--474},
  year    = {1972},
  doi     = {10.1109/TIM.1972.4314069}
}

@article{Crisp1971_ConceptGroupVelocity,
  title = {Concept of {{Group Velocity}} in {{Resonant Pulse Propagation}}},
  author = {Crisp, M. D.},
  year = {1971},
  journal = {Physical Review A},
  volume = {4},
  number = {5},
  pages = {2104--2108},
  publisher = {American Physical Society},
  doi = {10.1103/PhysRevA.4.2104}
}

@article{Garrett1970_PropagationGaussianLight,
  title = {Propagation of a {{Gaussian Light Pulse}} through an {{Anomalous Dispersion Medium}}},
  author = {Garrett, C. G. B. and McCumber, D. E.},
  year = {1970},
  journal = {Physical Review A},
  shortjournal = {Phys. Rev. A},
  volume = {1},
  number = {2},
  pages = {305--313},
  publisher = {American Physical Society},
  doi = {10.1103/PhysRevA.1.305}
}

@article{Smith1960_LifetimeMatrixCollision,
  title = {Lifetime {{Matrix}} in {{Collision Theory}}},
  author = {Smith, Felix T.},
  year = {1960},
  journal = {Physical Review},
  volume = {118},
  number = {1},
  pages = {349--356},
  publisher = {American Physical Society},
  doi = {10.1103/PhysRev.118.349}
}

@article{Toll1956_CausalityDispersionRelation,
  title = {Causality and the {{Dispersion Relation}}: {{Logical Foundations}}},
  shorttitle = {Causality and the {{Dispersion Relation}}},
  author = {Toll, John S.},
  year = {1956},
  journal = {Physical Review},
  volume = {104},
  number = {6},
  pages = {1760--1770},
  publisher = {American Physical Society},
  doi = {10.1103/PhysRev.104.1760}
 
}

@article{Wigner1955_LowerLimitEnergy,
  title = {Lower {{Limit}} for the {{Energy Derivative}} of the {{Scattering Phase Shift}}},
  author = {Wigner, Eugene P.},
  year = {1955},
  journal = {Physical Review},
  volume = {98},
  number = {1},
  pages = {145--147},
  publisher = {American Physical Society},
  doi = {10.1103/PhysRev.98.145}
}

@phdthesis{Eisenbud1948_FormalPropertiesNuclear,
    author = {Eisenbud, L},
    title = {The formal properties of nuclear collisions},
    school = {Princeton University},
    year = {1948}
}

@article{Bode1940_RelationsAttenuationPhase,
  author  = {Bode, H. W.},
  title   = {Relations between attenuation and phase in feedback amplifier design},
  journal = {Bell Syst. Tech. J.},
  volume  = 19,
  number  = 3,
  pages   = {421--454},
  year    = 1940,
  issn    = {0005-8580},
  doi     = {10.1002/j.1538-7305.1940.tb00839.x},
  langid  = {english}
}

@inproceedings{Kramers1927_DiffusionLumierePar,
  author    = {Kramers, H. A.},
  title     = {La diffusion de la lumi\`ere par les atomes},
  booktitle = {Atti del Congresso Internazionale dei Fisici (Como, 11--20 Settembre 1927)},
  volume    = {2},
  pages     = {545--557},
  year      = {1927},
  publisher = {Nicola Zanichelli},
  address   = {Bologna}
}

@article{Kronig1926_TheoryDispersionX,
  title = {On the Theory of Dispersion of X-Rays},
  author = {Kronig, R. de L.},
  year = {1926},
  journal = {Journal of the Optical Society of America},
  volume = {12},
  number = {6},
  pages = {547-557},
  publisher = {Optica Publishing Group},
  doi = {10.1364/JOSA.12.000547}
}
\clearpage

\setcounter{figure}{0}
\setcounter{equation}{0}
\setcounter{section}{0}
\renewcommand{\theHfigure}{supp.\arabic{figure}}      
\renewcommand{\theHequation}{supp.\arabic{equation}}

\onecolumngrid
\begin{center}
    {\large\bfseries Recovering phase-resolved scattering parameters from time domain pulse data utilizing complex time delay\\
    Supplementary Material\par}
    \vspace{1.5ex}
    Isabella L. Giovannelli\,\href{mailto:igiovann@umd.edu}{(igiovann@umd.edu)} and Steven M. Anlage\\[0.5ex]
    \textit{Maryland Quantum Materials Center, Department of Physics\\
    University of Maryland, College Park, Maryland 20742, USA}
\end{center}
\vspace{2ex}
\twocolumngrid


Here we present additional details and context surrounding our work. In Section I we go into our experiment setup in more detail along with Fig.\,\ref{ExperimentSetup_SuppMat}. In Section II we discuss how the choice of anchor pulse can alter results and how to choose one appropriately. Lastly, in Section III we provide a brief review and background on complex time delay.

\section{Experiment} 
\begin{figure}[ht!]
    \includegraphics[width=0.45\textwidth]{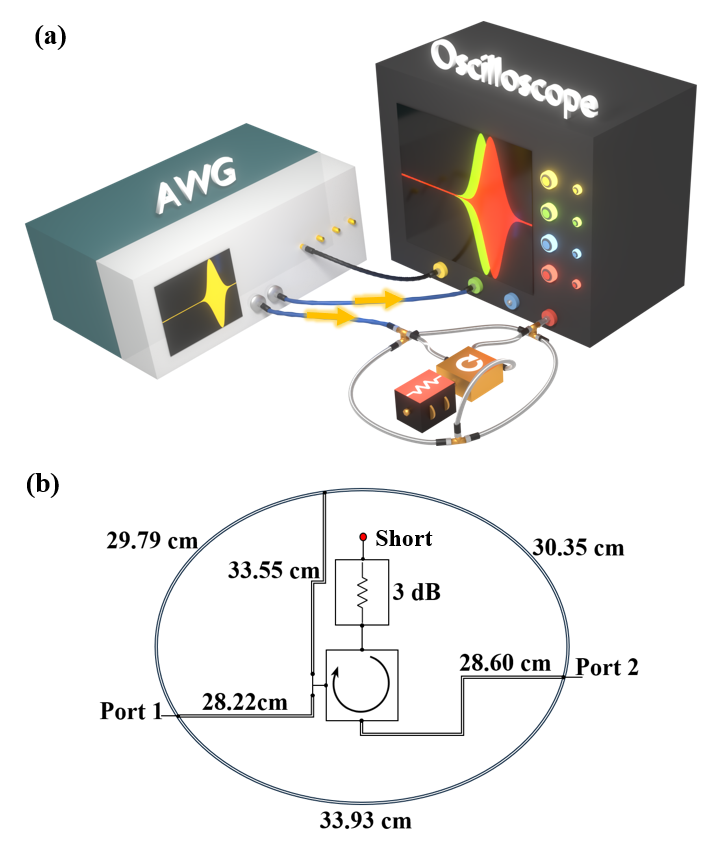}
    \caption{(a) Time domain pulse experiment setup. (b) Schematic of the resonator used for this experiment. The red dot attached to the 3 dB attenuator is a short circuit.  Lengths of the six coaxial cables making up the tetrahedral graph are specified.  The coaxial cables are connected together by tee-junctions.} 
    \label{ExperimentSetup_SuppMat}
\end{figure}

Figure \ref{ExperimentSetup_SuppMat}(a) shows a more detailed depiction of how the experiments are conducted. An arbitrary waveform generator (AWG) is used to create a pulse that is then sent through two identical length cables. One cable is connected to the resonant scattering system with the transmitted output measured on an oscilloscope. The other cable is directly connected to the oscilloscope and is used as a reference input pulse. This is similar to the setup used in Ref.\,\cite{Giovannelli2026_ChirpedPulseAnalysis}, which can be referred to for more details. 

Note that the scattering system explored in Ref.\,\cite{Giovannelli2026_ChirpedPulseAnalysis} is different than the one explored in this paper. Figure \ref{ExperimentSetup_SuppMat}(b) shows a detailed schematic of the wave-chaotic non-reciprocal microwave tetrahedral graph that is used as the resonator for this experiment. The circulator used is from Pasternack (PE83CR003) with a frequency range of 1-2\,GHz. The attenuator used is a Narda 4745-69 RF Step Attenuator with a frequency range of up to 18\, GHz. The system is nonreciprocal and hence both directions ($T_{21}$ and $T_{12}$) need to be measured independently in this time domain setup. For example, to measure the $T_{xy}$ direction, port y on the resonator is attached to the AWG while port x is attached to the oscilloscope.

\section{Influence of choice of frequency anchor}
\begin{figure}[ht!]
    \includegraphics[width=0.45\textwidth]{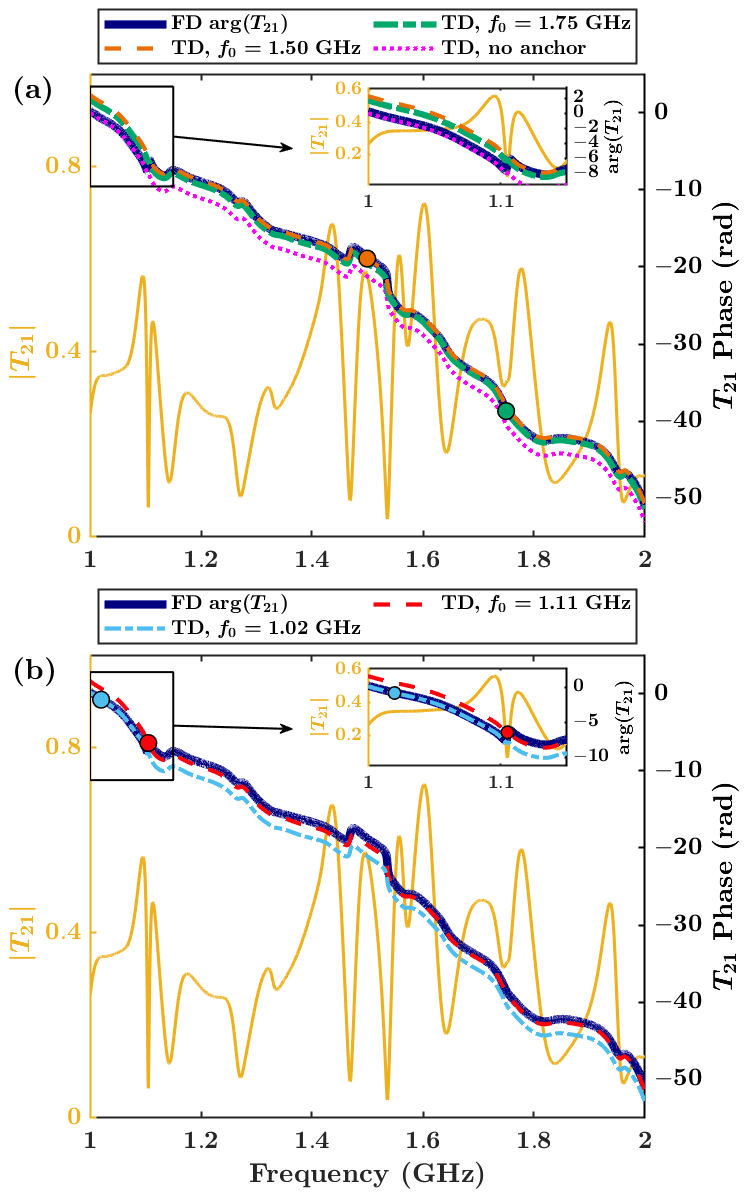}
    \caption{Examples of recovered transmission phase from the tetrahedral microwave graph for different choices of frequency anchors $f_0$. (a) The left axis (in gray) corresponds to the magnitude of the transmission scattering parameter for the case where the pulse travels from port 1 to port 2. The orange dashed line is the same data from Fig.\,3(c) in the main text. The green dashed line is for the case where the data from the pulse with a center frequency ($f_0$) of 1.75\,GHz is used as the anchor. The large orange and green dot mark the locations of the anchor frequency used for each curve. The solid blue line is the phase of the respective scattering parameter measured in the frequency domain using a network analyzer. The dotted magenta line is the data with no reference pulse used. (b) Identical to (a) except two different anchor frequency examples (blue and red dots) are given.} 
    \label{Anchor}
\end{figure}

If chosen correctly, the single anchor pulse at center frequency $f_0$ should work for the entire frequency band of a measurement. This means choosing a pulse that is not experiencing extreme dispersion associated with a sharp resonance or with a frequency bandwidth that is too large (with respect to the width of the resonance). This is illustrated in Fig.\,\ref{Anchor} which plots the time domain acquired phase data (dashed) with the corresponding frequency domain measured phase data (solid blue). In Fig.\,\ref{Anchor}(a) the orange dashed line is the same from Fig.\,3(c) in the main text. Plotted alongside it is the phase curve calculated using a different anchor pulse that is at the location of a sharp resonance. This choice of anchor performs worse because it was chosen at a point of strong dispersion. Additionally, the dotted magenta curve is the phase derived without applying any anchor or integration constant. 

Figure \ref{Anchor}(b) shows two additional anchor examples that are chosen in the region where there is the worst agreement for phase recovered from time-domain and frequency-domain methods. We see from the blue dashed line that if the anchor pulse is chosen to be in the region of interest and not on a sharp resonance, it can remove the discrepancy between the time domain and frequency domain data, but only for a short range of frequencies and not the entire band. This example is plotted with another example in red where an anchor pulse is again chosen at a resonance. Here we see again that that leads to disagreement. The no anchor case shown in Fig.\,\ref{Anchor}(a) agrees with this portion of the data since it is equivalent to choosing an anchor at 1\,GHz.

The main takeaway is that the anchor pulse frequency $f_0$ has to be chosen with some care. It should be at a center frequency where the system is not experiencing a sharp resonance or anomalous dispersion. In general it is imperative to use pulses with frequency bandwidths that are small enough to resolve the dispersive features of the system in the band of interest. However, as shown in the blue dashed curve in Fig.\,\ref{Anchor}(b), this constraint can be locally worked around if an anchor is chosen in the region of discrepancy and if it is not experiencing a resonance.




\section{Complex Time Delay}
Complex time delay is a generalization of Wigner-Smith time delay, which was originally developed in the context of elastic nuclear scattering by Wigner and his graduate student Eisenbud in the 1950s \cite{Eisenbud1948_FormalPropertiesNuclear,Wigner1955_LowerLimitEnergy}. This idea was later expanded on in the 1960s by Smith to include inelastic scattering \cite{Smith1960_LifetimeMatrixCollision}. They developed their model assuming a unitary scattering matrix ($S$) with eigenvalues $e^{i\theta_a}$ $a\in[1,M]$ where $M$ is the number of scattering channels. Wigner-Smith time delay ($\tau_W$) can then be defined in two equivalent ways. The first is as the average of the sum of the partial time delays $\left(\tau_a=d\theta_a/dE\right)$ from each channel. The other is as an average of the sum of proper time delays ($\tau_p$) which are eigenvalues of the Wigner-Smith matrix $\left(\hat{Q}=i\hbar\frac{dS^{\dagger}}{dE}S\right)$. Since $S$ is unitary, both versions are equivalent and proportional to the trace of $\hat{Q}$: 
\begin{align}
    \tau_W(E)=\frac{1}{M}\sum_{a=1}^{M}\tau_a=\frac{1}{M}\sum_{p=1}^{M}\tau_p=\frac{1}{M}\text{Tr}\,\hat{Q}
\end{align}
Complex time delay is an extension of $\tau_W$ to subunitary scattering systems ($S^\dagger S\leq I$) and hence can be applied to systems with loss. It was proposed in 2021 by Chen, Anlage and Fyodorov \cite{Chen2021_GeneralizationWignerTime}, where they defined complex time delay as,
\begin{align}
    \tau(E,\gamma)&=\frac{-i}{M}\frac{\partial}{\partial E}\text{log}\left[\text{det}\,S\right] \label{Eq: CTD}\\
    &= \sum^N_{n=1}\left(\frac{1}{E+i\gamma-z_n}-\frac{1}{E+i\gamma-\mathcal{E}_n}\right)\\
    &=\text{Re}[\tau]+i\,\text{Im}[\tau]
\end{align}
where $z_n$ and $\mathcal{E}_n$ are the zeros and poles of the scattering matrix respectively and $\gamma$ is uniform absorption strength. 

Later in 2022, Chen and Anlage \cite{Chen2022_UseTransmissionReflection} generalized the concept of complex time delay to any element of the scattering matrix, such as transmission ($\tau_T$, known as $\tau_{xy}$ in the main text) and reflection ($\tau_R$). (The concept of complex \textit{transmission} time delay had been previously proposed by Asano, \textit{et al}. \cite{Asano2016_AnomalousTimeDelays})  This is done using the transmission ($T,T'$) and reflection ($R,R'$) submatrices of the scattering matrix in place of $S$ in Eq.\,\ref{Eq: CTD}, where $S=\begin{bmatrix} R & T' \\ T & R' \end{bmatrix}$. Since transmission and reflection are submatrices of $S$, they are always complex and subunitary regardless of whether $S$ is unitary or not. In other words, submatrices of $S$ only tell part of the story and hence flux is not conserved. Flux can only be conserved for matrices that describe all scattering channels, including those involving loss and coupling.  Note that complex time delay was further generalized to that arising from all scalar functions that can be formed from the scattering matrix \cite{Shaibe2025_SuperuniversalStatisticsComplex,Shaibe2025_SuperuniversalStatisticsTopological}.

\subsection{Interpretations}
Complex time delay is meant to quantify how long a wave or particle lingers in a scattering system before exiting. It can be broken up into transmission and reflection components, where transmission (reflection) time delay is nominally the time it takes for a wave to be transmitted (reflected) out of the scattering system. In addition to being complex, the real and imaginary components of these quantities can both be either positive or negative. This raises the question of how to physically interpret these quantities.

Negative real time delay was examined theoretically by Garrett and McCumber in 1970 \cite{Garrett1970_PropagationGaussianLight} and experimentally demonstrated by Chu and Wong in 1982 for light pulses interacting with a single isolated absorptive mode \cite{Chu1982_LinearPulsePropagation}. Negative time delay occurs when the group velocity ($v_g$) of the time-domain pulse surpasses the speed of light $c$, or has a negative speed. This typically occurs in regions of large anomalous dispersion (e.g. the system is excited near one or more narrow resonances) \cite{Boyd2002_SlowFastLight}. In the $v_g>c$ case the peak of the pulse traveling through an anomalously dispersive medium arrives before an equivalent pulse traveling through vacuum \cite{Stenner2003_SpeedInformationFast}. In the $v_g<0$ case the peak of the pulse leaves the medium before the peak of the incident pulse  enters \cite{Gehring2006_ObservationBackwardPulse}. This unintuitive phenomena is the result of extreme re-weighting of the Fourier components of the pulse as it travels through the medium, causing shifts in the center of the pulse and its leading edge. The overall pulse character is maintained as long as the frequency bandwidth of the pulse is smaller than the width of the resonance being excited in the medium \cite{Garrett1970_PropagationGaussianLight,Boyd2002_SlowFastLight}. Remarkably, negative real part of complex time delay is also observed in media with gain \cite{Wang2000_GainAssistedSuperluminal}, as well as loss, and in systems with nonlinear wave mixing \cite{Bortolozzo2010_SlowFastLight}. Recently, in a purely quantum mechanical measurement of single photons traveling through a cloud of resonantly absorbing atoms a negative real part of time delay was observed \cite{Angulo2024_ExperimentalEvidenceThat}, and its value is equal to the group delay, suggesting a deep connection between complex time delay and quantum weak measurements.

Imaginary transmission time delay was first interpreted by Asano \textit{et al}.~\cite{Asano2016_AnomalousTimeDelays} as a center-frequency shift in the pulse rather than a time shift.  
They note that this relationship is similar to that between frequency shifts and angular Goos-H{\"a}nchen shifts \cite{Balcou1997_DualOpticalTunneling,Kogelnik1974_RaysStoredEnergy,Chan1985_AngularShiftGaussian,Merano2009_ObservingAngularDeviations,Bliokh2013_GoosHanchenImbert}, as well as frequency shifts and the imaginary part of quantum weak measurement values \cite{Aharonov1988_HowResultMeasurement,Steinberg1995_HowMuchTime,Aharonov2003_SuperluminalTunnellingTimes,Solli2004_FastLightSlow,Brunner2004_DirectMeasurementSuperluminal,Brunner2010_MeasuringSmallLongitudinal}.  Asano, \textit{et al.}, make the theoretical connection between imaginary time delay and pulse center frequency shift but do not present corresponding experimental results. In two recent papers \cite{Giovannelli2025_PhysicalInterpretationImaginary,Giovannelli2026_ChirpedPulseAnalysis}, we extend this work by presenting the corresponding experimental results directly demonstrating the relationship between imaginary time delay and pulse center-frequency shift.

\subsection{Applications}
Complex time delay (CTD) has a variety of different uses, one being that it is very good at retrieving information about a realistic lossy scattering system that would otherwise be difficult or impossible to acquire. For example, it can be used to find the poles and zeros of the scattering matrix in the complex frequency plane\,\cite{Chen2021_GeneralizationWignerTime,Chen2022_UseTransmissionReflection}. This is done by writing both its real and imaginary parts as a sum of Lorentzians in frequency with the poles and zeros as parameters. Fitting these Lorentzians for the real and imaginary parts of CTD together allows for the pole/zero locations to be recovered, and complex det\,$S$ can then be extended into the entire complex frequency plane. For transmission CTD, the subject of the main text, the poles and zeros decomposition are given in equations\,\ref{Eq: Re tauT}-\ref{Eq: Im tauT} below \cite{Chen2022_UseTransmissionReflection}. The poles and zeros of $\text{det}\,T$ are written as $t_n=\text{Re}\,t_n+i\,\text{Im}\,t_n$ and $\mathcal{E}_n=E_n-i\,\Gamma_n$ respectively. Note that $\tau_T$ has the same poles as $\tau$.

\begin{widetext}
\begin{align}
    \tau_T(E;\gamma) &= -i\frac{\partial}{\partial E}\log\det T(E+i\gamma) \label{Eq: tauT def}\\
    &= \mathrm{Re}\,\tau_T(E;\gamma) + i\,\mathrm{Im}\,\tau_T(E;\gamma), \label{Eq: tauT split}\\
    \mathrm{Re}\,\tau_T(E;\gamma) &= \sum_{n=1}^{N-M}\frac{\mathrm{Im}\,t_n-\gamma}{(E-\mathrm{Re}\,t_n)^2+(\mathrm{Im}\,t_n-\gamma)^2}
    + \sum_{n=1}^{N}\frac{\Gamma_n+\gamma}{(E-E_n)^2+(\Gamma_n+\gamma)^2}, \label{Eq: Re tauT}\\
    \mathrm{Im}\,\tau_T(E;\gamma) &= -\left\{\sum_{n=1}^{N-M}\frac{E-\mathrm{Re}\,t_n}{(E-\mathrm{Re}\,t_n)^2+(\mathrm{Im}\,t_n-\gamma)^2}
    - \sum_{n=1}^{N}\frac{E-E_n}{(E-E_n)^2+(\Gamma_n+\gamma)^2}\right\}. \label{Eq: Im tauT}
\end{align}
\end{widetext}

Complex time delay can also be used to locate coherent perfect absorption (CPA) points where a particular injected wavefront is completely absorbed with no transmission or reflection\,\cite{Chen2020_PerfectAbsorptionComplex,Chen2021_GeneralizationWignerTime,Shaibe2025_SuperuniversalStatisticsComplex,Shaibe2025_SuperuniversalStatisticsTopological,Erb2026_UnifiedApproachControlling}. This is done by using the fact that $\text{Re}[\tau]$ diverges and changes sign exactly when the imaginary part of the zero ($z_n$) is equal to the uniform loss in the system \cite{Ma2024_ExperimentalRealizationAnti}. 

Lastly, complex time delay can be used to quantify the number poles of the scattering matrix with imaginary part exceeding the uniform attenuation in lossy subunitary scattering systems\,\cite{Chen2021_StatisticsComplexWigner,Shaibe2025_SuperuniversalStatisticsComplex}. It was found that the average of $\text{Re}[\tau]$ counts such poles, and the $\text{Re}[\tau]$ distribution tail follows a universal $\text{Re}[\tau]^{-3}$ law that is independent of geometry, symmetry, and degree of loss in the system \cite{Shaibe2025_SuperuniversalStatisticsComplex,Shaibe2025_SuperuniversalStatisticsTopological}.


%

\end{document}